\documentclass[final]{hubsarxiv}

\usepackage{tabularx}

\makeatletter
\newcommand{\ethics}[1]{\hubs@backpara{Ethical approval}{#1}}
\makeatother

\title{Validating LLM Occupant Agents Against Measured Behavior, Load, and Dynamic-Pricing Demand Response}
\shorttitle{Validating LLM occupant agents}
\shortauthors{Jung}
\author{Wooyoung Jung\affmark{a,}\corrmark\orcid{0000-0003-2746-4983}}
\affil{\affmark{a}Department of Civil and Architectural Engineering and Mechanics, University of Arizona, Tucson, AZ, USA}
\corresponding{wooyoung@arizona.edu}
\paperno{2026-012}
\paperdate{December 2026}
\versionnote{v1 (2026-12-19): first release.}
\license{CC BY-NC-ND 4.0}
\abstract{Large language models (LLMs) offer a promising way to simulate occupant behavior, a long-standing
challenge in building energy modeling. However, existing LLM occupant agents are grounded in small
or hand-authored persona samples and are rarely validated against independently measured behavior
and energy. This study validates an LLM occupant agent that separates routine from reasoning. The
routine comes from the American Time Use Survey (ATUS), and the LLM decides how the occupant acts on
it given a comfort preference and an electricity price. Because the routine is blind to price, any
price response comes from the LLM. The routine was tested against annotated activities in 30 smart
homes and metered cooking load in 19 homes, and the price response of three LLMs was tested against
a residential dynamic-pricing trial. Replayed ATUS diaries with day-to-day variation matched
measured activity more closely than a fixed schedule (Kullback--Leibler (KL) divergence $0.23$ vs.\
$0.38$). Activities sampled from ATUS hourly distributions placed cooking load at the right times of
day (Pearson $r=0.91$), with a lower KL divergence than the few-shot grounding of prior LLM
occupants ($0.07$ vs.\ $0.48$, $p\approx0.006$). Every agent that responded to high prices curtailed
its load. The frontier model responded most often ($74\%$ of agents), and its mean effect of
$-7.5\%$ of controllable load is of the same order as the measured $-7.2\%$ of whole-household load,
although one agent contributes strongly to that mean. Agents did not shift load into cheaper hours.
These results show that population-grounded LLM agents can supply realistic, price-responsive
occupant behavior to building energy and demand-response studies.}

\begin{document}
\maketitle

\section{Introduction}

Buildings are occupied by humans---complex systems whose decision-making is heterogeneous, 
context-dependent, and adaptive---and consume a significant portion of end-user energy to
support their needs~\cite{iea2022buildings}. Yet the occupant models embedded in most building 
energy tools remain weak proxies for this behavior~\cite{yan2015occupant}. Deterministic schedules 
ignore variability, and data-driven models — built from historical sensor distributions — often focus 
on measuring targeted behaviors (e.g., thermostat setpoint adjustments or occupancy)~\cite{jung2019hitl,jung2023ross} without the 
context of occupants' decision-making processes---that is, they record what occupants do without 
modeling how or why they do it. Ultimately, because they rely only on collected historical data, 
these models are limited in their ability to reproduce the diversity and complexity of human behavior 
in buildings.

In recent years, agentic artificial intelligence (AI), supported by the rapid development
of large language models (LLMs)~\cite{vaswani2017,brown2020}, has emerged as a promising tool for 
modeling reasoning and decision-making in complex systems~\cite{wei2022,wang2024survey}. Their 
capability to process and generate natural language allows them to understand and respond to different 
contexts, memorize past patterns, and reason about actions while considering preferences and 
goals---capturing the complexity and adaptability of human decision-making that the legacy occupant 
behavior models cannot. A growing body of work has begun applying LLMs to occupant modeling in 
buildings, establishing a new paradigm in the building energy field~\cite{arslan2026survey,jung2026buildocc}.

However, two limitations remain in the current state of LLM occupant agents. First, these agents
are typically grounded in small, hand-authored, or synthetically generated persona samples---for
example, a set of LLM-generated personas rather than sampled real people~\cite{leng2025agentsense}---leaving
open whether their routines reflect how a real, representative population lives. Second, no agent has
been validated against the energy that real occupant behavior produces. Where validation reaches
energy-relevant decisions at all, the comparison is against a \emph{computed optimum}---the
mathematically best decision an optimizer can find---rather than measured behavior: an appliance
schedule compared to the cheapest schedule an optimizer can compute~\cite{elmakroum2026agentic}, or
battery decisions to a mathematically optimal control policy~\cite{chen2026behavioral}. Such
comparisons establish that an agent can act \emph{optimally}, not that it acts like a real occupant. Where validation instead uses measured
behavior, it stops at the activity level~\cite{leng2025agentsense}: reproducing what occupants do is
not shown to reproduce the appliance-use timing, thermostat operation, and demand response that
actually determine a building's energy.

To address these gaps, this study validates an LLM occupant agent grounded in thousands of real
activity diaries from the American Time Use Survey (ATUS) and evaluates it against independent datasets 
of measured occupant behavior and energy use. In other words, the central research question of this study is:

\begin{quote}
\emph{Can an LLM occupant agent represent realistic routines and adaptive behaviors without being
fit to the data it is validated against?}
\end{quote}

Answering this question requires a design in which the grounding produces realistic behavior yet
is independent of the signal whose effect is under test---so that any response to that signal comes
from the model's reasoning, not from the grounding. This study meets that requirement by
separating the agent's routine from its reasoning---a separation that structures both the system and
this paper's argument. The ATUS-driven schedule sets the occupant's routine identity (who the agent
is and what it does when); the LLM then decides how the occupant acts on it, reasoning over a comfort
preference (how much temperature deviation the occupant tolerates) and any energy signal it receives,
such as a dynamic price. This lets each responsibility be validated against a different measured
dataset and---crucially---makes the price response attributable to the LLM: because the grounded
routine is blind to price by construction, any change in load under a price signal comes from the
LLM's action, not the schedule. Grounding in population data need not mean simulating a population 
average; each agent instead replays one real diary-day, so the ensemble is a set of coherent, distinct 
individuals that reproduces the population without being tuned to any one person.

With this design, the study validates the LLM occupant agent against three independent tiers of
measured, real-world ground truth. The behavioral tier tests whether the ATUS-grounded routine 
reproduces measured activity data from an independent set of real households, using Kullback--Leibler
divergence (overall distributional mismatch)~\cite{kullback1951} and the Kolmogorov--Smirnov
statistic (the largest cumulative gap)~\cite{massey1951} to quantify the
similarity between simulated and measured activity distributions. The load-timing tier tests whether 
that same routine places appliance load at the right times of day, validated against measured 
circuit-level power from real households. The reactive tier tests whether the agent reproduces measured 
demand response to real dynamic-pricing signals recorded from a large-scale residential trial. Each tier 
is therefore validated against a different measured reference, at the level of claim it actually 
supports: routine realism, routine energy consequence, and the agent's measured price response.

Ultimately, the contributions of this study are as follows: (1) multi-tier validation against measured
reality, with each of the three tiers above reported at its correct level of claim; (2) the first
validation of an LLM occupant agent's price response against measured demand response, made
attributable by a routine held blind to price; and (3) evidence that population-level grounding
alone---without a fine-tuned behavioral model for any specific occupant or household---reproduces
real occupant behavior and energy-relevant load timing.
Together, these results provide empirical evidence that population-grounded LLM occupant agents can
reproduce measured behavior and energy use, with implications for occupant models that inform
building design, operation, and demand-response policy.

\section{Evolution of Occupant Behavior Modeling}
\label{sec:related}

Occupant modeling has moved steadily toward greater behavioral realism~\cite{yan2015occupant,hong2016advances}
---from deterministic schedules, to data-driven distributions, to large language model (LLM) agents that 
reason about what an occupant does and why. This section traces that trajectory and the limitation each 
paradigm carried forward, then examines the emerging class of LLM occupant agents---what they achieve and 
the boundary they share.

\begin{figure}
  \centering
  \includegraphics[width=\linewidth]{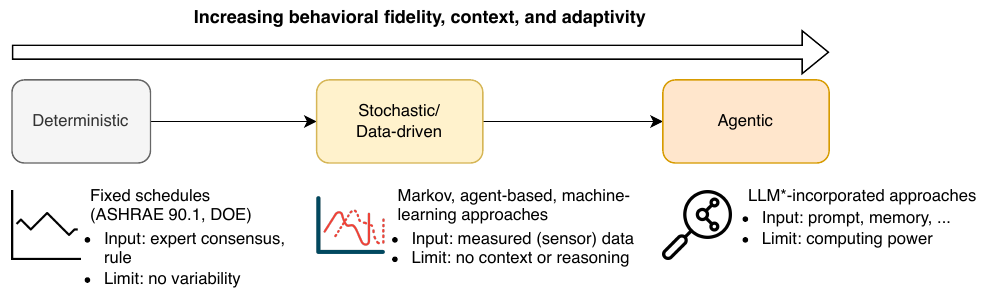}
  \caption{The evolution of occupant models, from deterministic schedules to agentic AI.
  Each paradigm consumes a richer representation of the occupant---a rule, a data distribution,
  then contextual reasoning---trading rigidity for fidelity and adaptivity.}
  \label{fig:evolution}
\end{figure}

Deterministic occupant models, such as the ASHRAE 90.1 and U.S. Department of Energy (DOE) schedules, 
are simple and appropriate for asset-based rating~\footnote{an approach that evaluates a building's 
energy performance based on the buildings' physical characteristics rather than its actual energy 
use}~\cite{ashrae901,doe2023prototypes,ye2024loads}, but their rigidity precludes any behavioral fidelity or adaptivity
that occupants exhibit in the real world. In addition, their lack of context and reasoning---they
are typically set by committee consensus and then reused over time---is a fundamental limitation for 
energy modeling. Ultimately, they undermine the energy estimates they produce, deviating from measured 
energy use by 20--50\%~\cite{dewilde2014,vandronkelaar2016}. A gap of this size is large
enough to invalidate the decisions such estimates are meant to support---oversizing HVAC equipment,
underestimating peak demand charges, or misjudging the savings of an efficiency retrofit.

To address this limitation, stochastic and data-driven models emerged, including Markov models, 
agent-based models, and machine learning approaches~\cite{page2008,feng2015,richardson2010,widen2010,jung2023ross}. 
These models are based on measured distributions of occupant behavior, such as validated sensor 
data (e.g., occupancy and thermostat adjustments), to capture variability and uncertainty in 
occupant behavior. Due to increased availability of sensor data contributed by affordable internet of 
things (IoT) devices and advances in data-driven modeling, including machine and deep learning, these 
models have become more sophisticated and capable of capturing complex patterns in occupant 
behavior~\cite{hong2016advances,dooca2015,woo2025infrared}. In addition, it has opened the door for personalized occupant 
modeling, where models can be tailored to individual occupants based on their unique behavior patterns 
and preferences~\cite{kim2018personal,kim2018paradigm,jung2019comparative,jung2026language}. The occupant modeling community collaboratively 
gathered and shared datasets to support this evolution~\cite{yan2017annex66,obrien2020annex79}.
However, these models still fall short of capturing the full complexity of human behavior and
decision-making: data collection mainly targets the action of interest (e.g., occupancy) rather
than its context (e.g., why the occupant is doing it), so these models capture the distribution of
an action without explaining why it occurs, how actions relate to one another, or what influences
them.

\begin{table}
  \centering \small \setlength{\tabcolsep}{4pt}
  \caption{LLM occupant agents for buildings. Across prior work, grounding is small or hand-authored,
  none is validated against measured energy, and none against a measured reference independent of how
  the agent was built.
  (Energy = validated against measured energy; Independent = validated against a measured referent
  external to the agent's own construction.)}
  \label{tab:related}
  \begin{tabularx}{\linewidth}{@{}l
      >{\raggedright\arraybackslash\hsize=0.90\hsize}X
      >{\raggedright\arraybackslash\hsize=0.85\hsize}X
      >{\raggedright\arraybackslash\hsize=1.25\hsize}X cc@{}}
    \toprule
    Study & Agent output & Grounding & Validated against & Energy & Independent \\
    \midrule
    Leng et al.~\cite{leng2025agentsense}         & Activities $\to$ sensor data     & LLM personas; Homer few-shot schedules & Downstream HAR accuracy      & $\times$ & $\times$ \\
    Lee \& Zhang~\cite{lee2026generative}         & Comfort, health, emotion ratings & 10 occupants, 1 building       & Same occupants' ratings               & $\times$ & $\times$ \\
    Nicholas et al.~\cite{nicholas2026generative} & Control actions $\to$ energy      & Hand-authored personas        & Physics-based simulation (ASHRAE 140) & $\times$ & $\times$ \\
    Rende et al.~\cite{rende2025negotiating}      & Thermostat vote, happiness       & Random personality traits     & Internal trends; simplified cost      & $\times$ & $\times$ \\
    Chen et al.~\cite{chen2026behavioral}         & Battery charge, discharge        & 3 persona prompts             & Dynamic-programming optimum (simulated) & $\times$ & $\times$ \\
    \bottomrule
  \end{tabularx}
  \vspace{2pt}
  \parbox{\linewidth}{\footnotesize\emph{Note.} ASHRAE~140: standard method of test for
  building energy simulation programs; HAR: human activity recognition.}
\end{table}

A growing line of work applies LLMs to occupant modeling due to their contextual reasoning
and decision-making capabilities. Beyond occupant simulation, LLMs have also been applied to
occupant-centric HVAC control and residential home energy management~\cite{lyu2026llm,qi2026energy,he2025context,elmakroum2026agentic,jung2026hema,jung2026ecofeedback,jung2026hemseval},
to multi-agent assistants for building-related tasks~\cite{jung2026hbi,jung2026brick}, and to the human--AI
interaction that surrounds such systems---how users prompt them, how chain-of-thought scaffolding
shapes their energy recommendations, and how user domain knowledge and AI literacy affect the
outcome~\cite{jung2026prompt,jung2026cot,jung2026collab}.
Table~\ref{tab:related} characterizes five representative systems
along the axes that matter for building energy: what the agent produces, how its behavior is grounded,
and what it is validated against. These systems illustrate both the breadth of this paradigm and 
a consistent boundary. Leng et al.'s AgentSense~\cite{leng2025agentsense} uses LLM agents to generate 
virtual activity and sensor streams in simulated homes as training data for human activity recognition (HAR), 
and is evaluated by the downstream accuracy of recognizers trained on that synthetic data. 
Lee \& Zhang~\cite{lee2026generative} model perception rather than action: agents built from ten real 
occupants of a single building, each given a retrieval-based evolving memory, reproduce subjective comfort, 
health, and emotion ratings, matching the same occupants' Likert responses closely (comfort MAE $0.09$). 
Nicholas et al.~\cite{nicholas2026generative} take the first step toward energy, coupling memory-driven
occupants---who switch lights, adjust setpoints, and open windows through natural-language
negotiation---into a physics-based simulator verified against ASHRAE~140 test cases; yet the occupants
are hand-authored and compared only simulation-to-simulation, and the authors caution their results
are not a validation of occupant realism. Rende et al.~\cite{rende2025negotiating} push the multi-agent
direction furthest, simulating personality-driven thermostat negotiation across a 116-node social
network in which agents re-weight friendships by how well others' votes align with theirs, though the
personalities are randomly assigned and ``energy'' is an abstract unit-cost proxy. Chen et
al.~\cite{chen2026behavioral} move from occupants to assets, prompting agents typed by the Myers--Briggs Type
Indicator (a popular personality typology) to schedule
a home battery against a dynamic-programming optimum in a synthetic-price simulation. These works show 
that LLM agents can plausibly produce activities, perceptions, control actions, negotiations, and dispatch 
decisions---but each is anchored to a different, largely non-energy referent (synthetic-data utility, 
self-reported ratings, a reference simulator, internal social trends, a simulated optimum), and in every 
case the behavior is elicited by a hand-crafted persona or trait prompt.

These referents share a revealing property: each is internal to the study that produced it---the same
occupants who authored the agents, the authors' own simulator or optimum, or a classifier trained on
the agent's synthetic output. None is an independent, measured reference external to how the agent was
built. It therefore remains untested whether an agent grounded on one source can reproduce measured
behavior---and the energy that behavior produces---on an instrument it was never shown.

These two paradigms have complementary weaknesses. Data-driven models ground behavior in population
data but cannot reason about its context; LLM occupant agents reason about context fluently but
ground themselves in a handful of hand-authored personas. A faithful occupant model needs both
population realism and contextual reasoning, yet neither paradigm supplies both.

\section{Occupant Agents through BuildOcc}
\label{sec:platform}

\begin{figure}
  \centering
  \includegraphics[width=0.85\linewidth]{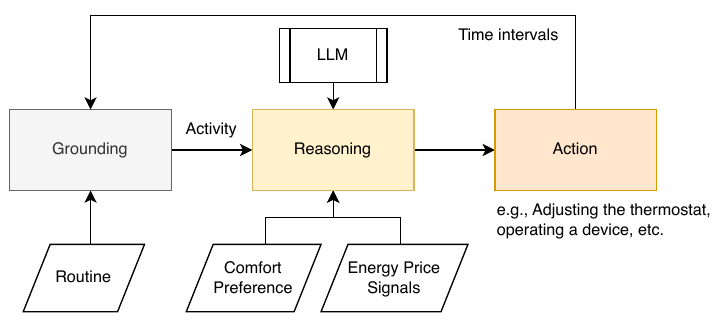}
  \caption{The BuildOcc occupant-agent pipeline. A demographic persona and a real time-use diary set
  the routine (what the occupant does and when); the LLM reasons over that activity, a persona-set
  comfort preference, and any energy signal to decide the action (how the occupant acts). This
  process is repeated at every 15-minute timestep, producing a full day of activity and load. }
  \label{fig:division}
\end{figure}

This study uses BuildOcc, a platform that generates LLM occupant agents through a three-stage pipeline
(Figure~\ref{fig:division}) for building simulation, as the instrument under validation. Specifically, 
it assigns a demographic persona, grounds that persona's daily routine in a real time-use diary, and 
adds an LLM reasoning layer that decides how the occupant acts. The pipeline's defining property---the 
one this paper's validation exploits---is that the routine and the reasoning are separated: the diary 
fixes what the occupant does and when, while the LLM decides \emph{how} to act on it. Only the platform's 
design is summarized here; its full architecture, programmatic interfaces (a Python library, a REST 
API~\cite{fastapi2023}, and a Model Context Protocol server~\cite{mcp2024}), and memory model are described
in the software release~\cite{jung2026buildoccsw,jung2026buildocc}.

\textbf{Persona.} BuildOcc first draws a demographic persona from one of four population strata---an
employed single adult, a retired older adult, an employed parent, or an unemployed adult. The persona
carries the demographic attributes that condition the rest of the pipeline, including a comfort
preference (a temperature-tolerance band, modulated by the persona's income, and a
preferred-temperature offset)~\cite{dedear1998,jung2019comparative} that the reasoning layer later weighs.

\textbf{Routine.} BuildOcc grounds the persona's daily routine in the American Time Use Survey 
(ATUS)~\cite{bls2024atus}, a large national survey in which tens of thousands of respondents each 
record a complete diary of one real day---the sequence of activities they performed and when. 
A naive use would ask, independently at each 15-minute step, ``what is a person of this demographic 
typically doing now?'' and sample the population's activity distribution; that reproduces the 
aggregate activity mix but yields an incoherent day, because independent draws make the agent 
flip between activities far more often than any real person, producing a statistical average 
that belongs to no one. BuildOcc instead grounds each agent in \emph{one real respondent matched to 
the persona's stratum}: the agent adopts a single ATUS diary\footnote{ATUS diary days run from 04:00 
to 04:00; activities are placed on this diary axis and coded with the official 2023 ATUS activity 
lexicon.} and follows that person's real activity sequence through the day. Because the sequence is 
a real diary, its ordering and durations are coherent by construction; because different agents 
adopt different respondents, the ensemble still reproduces the population. The routine thus targets 
population fidelity while generating realistic individuals---distinguishing this live use of time-use 
data from prior load models that consume such surveys as static schedules~\cite{schumann2023multi}.

\textbf{Reasoning.} At each 15-minute timestep the LLM perceives the environment, retrieves relevant
past observations from a memory~\cite{park2023}, and returns a structured action with its reasoning. 
Crucially, the LLM does not alter the routine---it does not change \emph{what} the occupant is 
doing---but decides \emph{how the occupant acts} on it: whether to adjust the thermostat or operate 
a device, reasoning over the current activity, the persona's comfort preference, and any energy signal 
such as a dynamic price. Because the routine is blind to price by construction and the comfort preference 
is a fixed persona attribute, a change in load when the price rises can only be the LLM's decision to 
trade a bounded amount of comfort for cost. The demand response is therefore attributable to the 
LLM---the property the reactive-tier validation relies on.

\section{Methodology}
\label{sec:methods}

Three validation tiers, applied systematically to the occupant agent, organize the evidence that 
follows: a \emph{behavioral} tier testing activity realism, a \emph{load-timing} tier testing 
appliance-use timing, and a \emph{reactive} tier testing price response. Each tier pairs a measured 
dataset, a comparison condition (or, for the reactive tier, a language model), and a metric, detailed 
in the following subsections.

\subsection{Datasets and ground truth}
\label{sec:datasets}
Validation datasets were selected against four criteria: real measured data from residential occupants;
a measurement granularity matching each tier's claim (annotated activities for behavior, appliance-level 
power for load, and measured demand under a real price signal for demand response); a sample of real 
households large enough that, once restricted to the homes each tier's claim requires, a population-level 
comparison remains possible; and public or institutional accessibility for reproduction. No single dataset 
is uniquely correct, but for each tier one candidate fits these criteria markedly better than the 
rest (Table~\ref{tab:candidates}).

For behavior, the requirement is fixed, in-home ambient sensing---the residential analogue of what a
simulated in-home occupant produces---paired with activity labels that map onto time-use categories.
The CASAS smart-home collection~\cite{cook2012casas} is the strongest fit among the surveyed options,
because it combines this sensing with enough homes to pool: after restricting to single-resident
homes---needed to attribute each recorded activity unambiguously to one occupant---30 homes remain
to validate against. ARAS and UCI-ADL provide the same style of ambient sensing but
instrument only two homes each, too few to form a population; ExtraSensory reaches 60 participants, but
through phone and watch sensors that follow the person rather than instrument a residence, so its signal
does not correspond to what an in-home occupant agent generates.

For load, the relevant test is appliance-use timing---whether the agent runs routine-driven appliances
(cooking, dishwashing, laundry) at the right times of day---which requires appliance- or circuit-level
submetering rather than a whole-house total. Pecan Street~\cite{pecanstreet} is the strongest fit: it
records full circuit-level power at one-minute resolution, and the export obtained for this study spans
30 Austin homes, of which 19 carry a metered cooking circuit that can be matched to a demographic
persona. REDD and UK-DALE also submeter at the circuit level but cover only six and five homes
respectively (REDD's roughly two-week span is likewise too short to characterize routine timing), and
AMPds2~\cite{makonin2016ampds2} a single home; IDEAL reaches 255 homes but meters whole-house aggregate
power, which cannot isolate the timing of an individual appliance regardless of scale.

The load tier therefore targets a specific and bounded slice of building energy. Decomposing
whole-home consumption across the submetered Pecan Street homes, roughly 62\% of summer electricity
is HVAC and about 75\% is non-behavioral in total---weather-, thermostat-, or schedule-driven
end-uses (air conditioning, electric-vehicle charging, pool pumps, refrigeration, water heating)
that no occupant-\emph{activity} model governs. The fraction an occupant agent's activities can
actually move---cooking, laundry, dishwashing, and general plug and lighting load---is about 11.5\%
of whole-home use. The tier is accordingly scored at the appliance level rather than as a
whole-building energy total: a whole-home hour-by-hour error (CVRMSE) would principally grade a
weather and HVAC model rather than occupant behavior, which is why it is framed as appliance-load
timing rather than building-energy accuracy.

For demand response~\cite{albadi2008summary,gyamfi2011price}, the test requires households exposed to a 
real, time-varying price alongside a comparable group that was not, so that the price-driven change can 
be separated from ordinary daily variation. The Low Carbon London dynamic time-of-use trial~\cite{lowcarbonlondon} 
is the only surveyed dataset that provides this: 1{,}122 of its 5{,}567 households received genuine day-ahead
high/low/normal price signals while the remaining 4{,}445 stayed on a flat rate, supporting a
difference-in-differences estimate of the measured response. CER Ireland randomizes cleanly but tests 
only static time-of-use tariffs rather than day-ahead dynamic prices; the Olympic Peninsula trial is 
small (116 homes) and published as a report rather than a released dataset; and SGSC, though comparable 
in scale, was not structured as a day-ahead dynamic-pricing experiment with a matched flat-rate control 
of the kind this estimate requires. The agent itself is grounded in ATUS; none of these three references
is that grounding source, which is what keeps the test independent. Price elasticity of controllable
household load is not specific to any one country's tariff structure, and the reactive tier tests the
direction and relative size of the response rather than a nation-specific level, so a U.K.\ trial is an
appropriate measured referent for an agent grounded in U.S.\ time use.

\begin{table}
  \centering \footnotesize \setlength{\tabcolsep}{5pt}
  \caption{Candidate measured datasets surveyed for each validation tier. Selection criteria: real
  residential measurement, granularity matching the tier's claim, population scale, and accessibility.}
  \label{tab:candidates}
  \begin{tabularx}{\linewidth}{@{}ll>{\raggedright\arraybackslash}Xl@{}}
    \toprule
    Dataset & Setting / scale & Measurement & Access \\
    \midrule
    \multicolumn{4}{@{}l}{\textit{Behavior --- activity recognition}}\\
    CASAS~\cite{cook2012casas}                   & 21 datasets           & ambient PIR/door; ADL labels  & public \\
    ARAS~\cite{alemdar2013aras}                  & 2 homes               & ambient binary; 27 activities & public \\
    UCI-ADL~\cite{ordonez2013adl}                & 2 apartments          & ambient binary; ADL labels    & public \\
    ExtraSensory~\cite{vaizman2017extrasensory}  & 60 users              & phone/watch context           & public \\
    \addlinespace
    \multicolumn{4}{@{}l}{\textit{Load --- appliance-use timing}}\\
    Pecan Street~\cite{pecanstreet}               & US; 722 homes         & appliance-level, 1-min        & university \\
    REDD~\cite{kolter2011redd}                   & US; 6 homes           & circuit-level; $\sim$2 weeks  & public \\
    UK-DALE~\cite{kelly2015ukdale}               & UK; 5 homes           & appliance-level               & public \\
    IDEAL~\cite{pullinger2021ideal}              & UK; 255 homes         & whole-house 1-s               & public \\
    \addlinespace
    \multicolumn{4}{@{}l}{\textit{Demand response --- dynamic pricing}}\\
    Low Carbon London~\cite{lowcarbonlondon}     & UK; 5{,}567 homes & dynamic price + flat control (difference-in-differences) & public \\
    CER Ireland~\cite{cer2012smartmetering}      & Ireland; 4{,}225 homes & static time-of-use RCT       & on request \\
    SGSC~\cite{ausgrid2014sgsc}                  & Australia; 6{,}031 homes & 30-min + appliance         & open \\
    Olympic Peninsula~\cite{hammerstrom2007olympic} & US; 116 homes & 5-min RTP/CPP              & report only \\
    \bottomrule
  \end{tabularx}
  \vspace{2pt}
  \parbox{\linewidth}{\footnotesize\emph{Note.} Counts are the size of each public release as of 2026;
  ongoing collections (e.g., Pecan Street Dataport, CASAS) continue to grow.}
\end{table}

\subsection{Conditions, baselines, and models}
\label{sec:conditions}
\begin{figure}
  \centering
  \includegraphics[width=\linewidth]{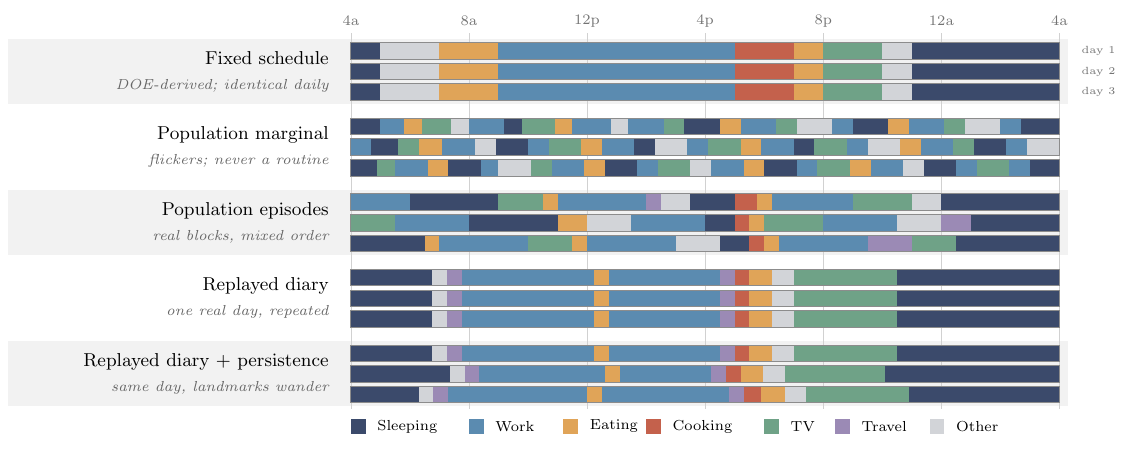}
  \caption{Illustrative activity profiles for each grounding condition (schematic). Each condition is
  shown as the same three consecutive days---one strip per day on a 4\,a.m.--4\,a.m.\ axis colored by
  activity; the day labels at right apply to all. \emph{Fixed schedule}: a DOE-prototype-derived day,
  identical daily. \emph{Population marginal}: flickers between activities, a routine belonging to no
  one. \emph{Population episodes}: realistic block lengths but incoherent order. \emph{Replayed diary}:
  one real respondent's day replayed identically (its three days match). \emph{Replayed diary $+$
  persistence}: the same day with wake and meal times wandering across days (its three days differ;
  retired-adult stratum only).}
  \label{fig:ladder}
\end{figure}

The validation compares along two axes: a grounding condition (Table~\ref{tab:conditions}) for the
behavioral and load tiers, and the language model for the reactive tier. A single grounded-versus-fixed-schedule
comparison, however, cannot say which part of the grounding design is responsible for any gain in
realism: sampling from the right population distribution, respecting an individual's behavioral coherence,
or capturing how a real person's timing actually varies from day to day. The five grounding conditions
instead form a ladder (Figure~\ref{fig:ladder}) that adds one such structural element at a time---population
distribution, episodic structure, individual identity, individual timing variability---so that any improvement
in the results can be attributed to a specific design choice rather than to grounding in general. Each of
these five is a selectable grounding mode in the platform, not a construct built only for this study, so the
ablation compares configurations BuildOcc can actually be run in. Two further
conditions position the study against the field's existing practice rather than against itself: an LLM
scheduled from AgentSense's own few-shot examples, and an LLM given no grounding at all.

\begin{table}
  \centering \footnotesize
  \caption{Grounding conditions compared.}
  \label{tab:conditions}
  \begin{tabularx}{\linewidth}{@{}
      >{\raggedright\arraybackslash\hsize=0.50\hsize}X
      >{\raggedright\arraybackslash\hsize=1.45\hsize}X@{}}
    \toprule
    Condition & Grounding \\
    \midrule
    Fixed schedule & Deterministic day derived from DOE prototype end-use schedules; no ATUS input \\
    Population marginal & Independent per-step sample from the ATUS population marginal \\
    Population episodes & Population marginal sampled by activity episode, not by step \\
    Replayed diary & One real ATUS respondent-day replayed verbatim \\
    Replayed diary + persistence & Replayed diary with CASAS-measured within-person timing variability (retired older adults only) \\
    AgentSense few-shot & Offline LLM schedule from AgentSense's prompt and its two Homer few-shot examples \\
    LLM, no grounding & The same AgentSense prompt with the few-shot examples removed \\
    \bottomrule
  \end{tabularx}
\end{table}

The fixed schedule is the study's control condition: a single deterministic day applied identically
to every agent, regardless of demographic stratum or day of week. Its hours are derived from the 
published hourly fractional schedules of the DOE residential prototype
building model, to generate zone temperatures~\cite{doe2023prototypes}, whose occupancy, lighting,
cooking-range, and plug-load profiles descend in turn from the NREL/Building~America residential
benchmark~\cite{wilson2014bahsp} and RECS appliance data~\cite{eia2023recs}. A fixed rule maps those
end-use fractions to activity categories, yielding a conventional single-household day---overnight
sleep, a morning meal, a daytime away-from-home block, and an evening of dinner preparation and
television---specified once for all days; the derivation and the resulting hour-by-hour profile are
given in Appendix~\ref{app:mappings} (Table~\ref{tab:fixed-sched}). This gives the baseline a
documented, citable provenance, while preserving its essential role: a single rigid routine, keyed 
only to the clock, that ignores who the occupant is---exactly the property of the deterministic schedules 
used in building-energy practice (e.g., ASHRAE~90.1~\cite{ashrae901,ye2024loads}, DOE). The two population
conditions sample directly from the ATUS marginal distribution for the agent's stratum: the population marginal
draws an activity independently at every 15-minute step, so a given agent's day carries no persistent routine,
while population episodes draws at the level of a whole activity episode, giving each activity a realistic
duration before the next is drawn. The two replayed-diary conditions instead assign the agent one real ATUS
respondent's diary-day, drawn from a bank of roughly 6{,}041 diary-days, so the agent's day is a single coherent,
real routine rather than a population average; the persistence variant further time-warps that diary's landmark
times---such as wake time---using within-person timing variability measured in CASAS (a quantity ATUS 
cannot supply, since it records each respondent for only a single day), so the same respondent's routine 
still shifts realistically from day to day, built for the retired-adult stratum only, the only one with CASAS
timing data at this scale. The remaining two conditions replace ATUS grounding with 
the comparison baseline: the AgentSense few-shot condition replays a schedule an LLM generated offline from 
AgentSense's original schedule-generation prompt and its two Homer-derived example schedules, while LLM, no 
grounding uses the identical prompt with those two examples removed, so the LLM invents a schedule from its
own priors alone.

For the reactive tier, three models spanning capability are compared, to separate a robust behavioral
property from an artifact of a single model: two open, locally run models---\texttt{qwen2.5:32b}~\cite{qwen2024qwen25}
and \texttt{mistral-nemo:12b}~\cite{mistral2024nemo}---and the frontier \texttt{Claude Haiku
4.5}~\cite{anthropic2025haiku}.

\subsection{Metrics}
\label{sec:metrics}
Each tier reports a different metric, chosen to match the level at which its claim is made; this
subsection defines each and explains how to read it.

The behavioral tier asks a \emph{population}-level question: do the agents distribute
their time across activities the way a real population of occupants does? It is not asking whether any
single agent reproduces one specific person's exact daily timeline. This matters because BuildOcc
generates occupants who are \emph{representative of a population} rather than copies of a named
individual, so the test pools all agents into one activity distribution and compares it against the
pooled distribution of all the real CASAS occupants. Concretely, index the nine activity categories
(sleeping, work, food preparation, and so on) by $i$; at each hour of day let $q_i$ be the fraction of
real occupants in category $i$ and $p_i$ the fraction of agents in it. The two lists of fractions,
$Q=\{q_i\}$ (real) and $P=\{p_i\}$ (simulated), are the distributions the two metrics below compare:
\begin{equation}
  \mathrm{KL}(P\|Q) = \sum_i p_i \log\frac{p_i}{q_i}, \qquad
  D = \max_x \left| F_P(x) - F_Q(x) \right|,
  \label{eq:kl-ks}
\end{equation}

{\small\noindent where $F_P$ and $F_Q$ are the cumulative distributions formed by summing $p_i$ and 
$q_i$ over the nine categories in a fixed order, and $x$ ranges over that ordering; the same ordering 
is applied to every condition and stratum, so $D$ is comparable across the conditions contrasted even 
though its absolute value is order-dependent.\par}
\vspace{\baselineskip}

The two metrics reward different things. The Kullback--Leibler divergence measures the \emph{overall}
mismatch, accumulating a penalty across all nine categories at once; working in log-ratios, it counts
proportional rather than absolute differences, is zero only when the two distributions are identical,
and grows as they diverge (lower is better). The Kolmogorov--Smirnov statistic instead reports the
\emph{single worst} discrepancy---the largest gap between the two cumulative distributions. An agent
can therefore score a low KL but a high KS if it matches most categories yet misses one badly: KL
rewards getting every category right, KS rewards avoiding any single large miss.

As a secondary, individual-level check, macro-averaged F1 scores the agent's per-timestep activity
category against one real occupant's timeline; because a population model cannot track one person's
day-to-day idiosyncrasies, a mode-predicting fixed schedule is expected to win this individual-level
score even where every grounded condition wins at the population level---the two metrics answer
different questions, not contradictory ones.

Load-tier timing is scored with the Pearson correlation coefficient $r$ between the agent's and the
real households' diurnal appliance-use profiles---the two curves of how often the activity that
drives the appliance (e.g., food preparation for cooking) occurs at each hour of the day. Here $r$ 
ranges from $-1$ to $1$ and measures only the shape of the timing: $r$ near $1$ means the agent 
places load at the same hours as real households, regardless of the absolute amount. Magnitude is 
then judged with two measures from ASHRAE Guideline
14~\cite{ashraeg14}:
\begin{align}
  \mathrm{CVRMSE} &= \frac{\sqrt{\sum_i (m_i - s_i)^2 / (n-1)}}{\bar{m}}, \label{eq:cvrmse}\\
  \mathrm{MBE} &= \frac{\sum_i (s_i - m_i) / (n-1)}{\bar{m}}, \label{eq:mbe}
\end{align}

{\small\noindent where the sum runs over the $n$ time steps of the day, $m_i$ and $s_i$ are the measured 
and simulated load at step $i$, and $\bar{m}$ is the mean measured load (used as the denominator so 
both quantities are expressed as a percentage of typical load).\par}
\vspace{\baselineskip}

The mean bias error (MBE) averages the signed
difference $s_i-m_i$: it is positive when the agent over-predicts load and negative when it
under-predicts, and it can sit near zero even when individual hours are wrong, because over- and
under-predictions cancel in the sum. The coefficient of variation of the root-mean-square error
(CVRMSE) instead squares each hourly error, $(m_i-s_i)^2$, before averaging and taking the square
root, so errors cannot cancel; it therefore measures how far the simulated profile departs from the
measured one hour by hour. Guideline 14's acceptance bands (CVRMSE $<30\%$, $|\mathrm{MBE}|<10\%$) were
defined for whole-building monthly energy; applied here to a single appliance's daily profile, they
set a reference scale rather than a pass/fail bar.

The reactive tier compares two structurally different estimators of the same real quantity---the
demand response caused by a price signal. The ground truth is a between-household
difference-in-differences~\cite{angrist2009}, matched by hour of day so that the effect is not confounded with when
High-price events happen to fall:
\begin{equation}
  \Delta_{\text{real}} = \left(\mathrm{dynamic}_{\text{signal}} - \mathrm{dynamic}_{\text{Normal}}\right)
  - \left(\mathrm{flat}_{\text{signal}} - \mathrm{flat}_{\text{Normal}}\right).
  \label{eq:did}
\end{equation}

{\small\noindent where each term is an average household load: $\mathrm{dynamic}_{\text{signal}}$ and
$\mathrm{dynamic}_{\text{Normal}}$ are the dynamic-price households' load while a signal
(High or Low) is in effect and while prices are Normal, respectively, and $\mathrm{flat}$ denotes the
flat-rate control households.\par}
\vspace{\baselineskip}

Reading the equation in two steps: the first bracket,
$\mathrm{dynamic}_{\text{signal}}-\mathrm{dynamic}_{\text{Normal}}$, is how much the dynamic-price households
changed their load under a signal---their raw response. But some of that change would have happened
anyway (weather, the hour itself), so the second bracket measures the same before-and-after change for
the control households, who saw no signal, and subtracts it. What remains, $\Delta_{\text{real}}$, is
the change attributable to the price signal alone.

The agent side instead uses a within-subject counterfactual: three deep copies of one warmed
agent---run forward to a fixed 6 p.m. peak-price decision point so its memory and activity state
are established---decide under the real Low/Normal/High prices, and the effect is the change in
controllable load relative to the Normal copy:
\begin{equation}
  \Delta_{\text{agent}} = \mathrm{load}_{\text{ctrl}}(\text{price}) - \mathrm{load}_{\text{ctrl}}(\text{Normal}).
  \label{eq:did-agent}
\end{equation}

{\small\noindent where $\mathrm{load}_{\text{ctrl}}(\text{price})$ is the copy's controllable load---the power drawn by
appliances and HVAC the occupant can actually choose to adjust---when it decides under a given price,
and $\mathrm{load}_{\text{ctrl}}(\text{Normal})$ is the same for the Normal-price copy that serves as
its own baseline.\par}
\vspace{\baselineskip}

Equation~\ref{eq:did-agent} is evaluated separately for each of a model's twenty
agents (four strata $\times$ five seeds); the \emph{population effect} reported in
Table~\ref{tab:reactive} is the mean $\Delta_{\text{agent}}$ across the agents with a valid
High-price decision, as a share of controllable load, and the \emph{response rate} is the fraction of
those agents that curtail at all (a non-zero $\Delta_{\text{agent}}$) under the High price. All twenty
decisions are valid for the two local models. One Claude Haiku 4.5 decision returned an error and is
excluded, which leaves 19. Holding the agent identical and varying only
price is a cleaner contrast than the
between-household difference-in-differences, which needs a separate control group precisely because its two household groups
are not otherwise identical. Because $\Delta_{\text{agent}}$ is a share of controllable load while
$\Delta_{\text{real}}$ is a share of whole-household load, the two are not on the same denominator; the
response's \emph{sign and direction} are therefore the primary claim, and the magnitude comparison is a
secondary plausibility check, not a like-for-like match.

\subsection{Protocols and reproducibility}
\label{sec:protocols}
Table~\ref{tab:tiers} fixes the run design. The \textbf{behavioral} tier sweeps the five grounding
conditions across the 30 CASAS homes---28 retirement-community residents plus the aruba and milan
testbeds, an elderly-skewed population---with three seeds each. The behavioral tier is therefore
demonstrated chiefly on the retired-adult stratum, which serves as both the grounding demographic
(each agent draws a retired ATUS diary) and the validation population (the CASAS homes are single
retired residents); generalization to the working-age strata is carried by the load and reactive
tiers, which are demographically mixed. The \textbf{load-timing} tier reuses
those conditions over the 19 cooking-metered homes (1{,}193 home-days), comparing the diurnal
active-fraction curve of the cooking circuit against the agent's food-preparation activity, with no
power model beyond a category-to-circuit correspondence. The \textbf{reactive} tier sweeps three
language models over four strata and five seeds (20 agents per model), holding grounding fixed;
because every grounding-driven layer is price-blind by construction, only this tier can attribute a
response to the language model itself.

\begin{table}
  \centering \footnotesize
  \caption{The three validation tiers: the dataset each is scored against, what is varied across
  runs, the metric reported, and which half of the agent (Figure~\ref{fig:division}) it tests.}
  \label{tab:tiers}
  \begin{tabularx}{\linewidth}{@{}l
      >{\raggedright\arraybackslash\hsize=0.85\hsize}X
      >{\raggedright\arraybackslash\hsize=0.85\hsize}X
      >{\raggedright\arraybackslash\hsize=1.1\hsize}X
      >{\raggedright\arraybackslash\hsize=1.2\hsize}X@{}}
    \toprule
    Tier & Dataset & Varies & Metric & Tests \\
    \midrule
    Behavioral & CASAS, 30 homes & Grounding condition & KL, KS (population); F1 (individual) & The routine \\
    Load-timing & Pecan Street & Grounding condition & Pearson $r$; MBE, CVRMSE & The routine \\
    Reactive & Low Carbon London & Language model & Difference-in-differences & The LLM's price reasoning \\
    \bottomrule
  \end{tabularx}
\end{table}

The validation runs are configured to be repeatable. The grounding-driven results reproduce exactly
from their seeds, while a hosted language model may return small differences between runs. Two
settings support this: the language model is queried at temperature $T{=}0$,
which removes sampling randomness from its outputs, and every agent is instantiated from an integer
seed that fixes all remaining random draws. Within a stratum, that seed selects one distinct
individual from the demographic population---a specific age, sex, income bracket, and appliance set,
together with the single real ATUS respondent-day the agent replays. A given stratum--seed pair
therefore yields exactly the same individual on every run, while different seeds draw different
members of the same demographic group rather than re-running one person. (A non-zero temperature is
used only to generate documented behavioral-diversity banks, never in a scored comparison.) The
BuildOcc platform is openly released~\cite{jung2026buildoccsw}. The validation runs used a
development version that adds the replayed-diary grounding and the scoring code, which is available
from the author on request.

Multiple results per condition come from sweeping seeds: each seed instantiates a different individual
from the stratum, turning a single condition into a small ensemble of distinct simulated
occupants---three per home in the behavioral tier, five per stratum (twenty agents per model) in the
reactive tier. The seed count therefore governs how many individuals are sampled, not the statistical
power of the comparison: each tier's headline metric is reported with a 95\% bootstrap confidence
interval~\cite{efron1994} (percentile method, 2{,}000 resamples) taken over the real homes or agents
in its sweep---30 CASAS homes for the behavioral tier, 19 for the load tier, 20 agents per model for
the reactive tier (19 valid for Claude Haiku 4.5)---not over seeds. Seed counts are set for coverage and stability rather than power:
three individuals per home stabilize the per-home estimate at no API cost, while five per stratum
cover all four demographic groups while keeping the frontier-model runs, the only ones that call the
language model, tractable.

\section{Results}
\label{sec:results}

The results are presented tier by tier---behavioral, then load, then reactive---tracing the chain
from the agent's activities to the energy they produce.

\subsection{Behavioral tier: routine identity}
A first grounding attempt sampled the ATUS hourly marginal independently at each 15-minute step,
drawing the agent's activity anew at every timestep from the population's aggregate distribution
for that hour. This procedure treats a between-person mixture as within-person noise: the
resulting trajectory switches activities roughly 50 times per day, far more than the real occupant
it is meant to represent (a CASAS occupant logs approximately 22 switches per day), because the
agent is redrawn from the population average at each step rather than following a single coherent
behavioral trajectory. Replaying one real ATUS respondent-day per agent instead (the Replayed
diary condition) corrects this by construction: switches per day fall
to 13.7, and because the ensemble of replayed diaries still reproduces the population from which
it was drawn (its distributional mismatch from the source ATUS distribution is negligible, marginal KL $\approx 0.0032$), population
fidelity is preserved rather than traded away for coherence.

\begin{table}
  \centering \footnotesize
  \caption{Behavioral tier, 30 single-resident CASAS homes.}
  \label{tab:behavioral}
  \setlength{\tabcolsep}{4pt}
  \begin{tabular}{@{}lccc@{}}
    \toprule
    & Individual & \multicolumn{2}{c}{Population $\to$ population} \\
    \cmidrule(l){3-4}
    Condition & HAR macro-F1 & KL & KS \\
    \midrule
    Fixed schedule                & \textbf{0.170} & 0.376 {\scriptsize[0.292, 0.483]} & 0.205 {\scriptsize[0.179, 0.228]} \\
    Population marginal           & 0.166 & 0.297 {\scriptsize[0.264, 0.450]} & \textbf{0.053} {\scriptsize[0.039, 0.091]} \\
    Population episodes           & 0.146 & 0.262 {\scriptsize[0.224, 0.426]} & 0.054 {\scriptsize[0.039, 0.087]} \\
    Replayed diary                & 0.152 & 0.302 {\scriptsize[0.242, 0.419]} & 0.074 {\scriptsize[0.050, 0.125]} \\
    Replayed diary + persistence  & 0.145 & \textbf{0.226} {\scriptsize[0.158, 0.369]} & 0.081 {\scriptsize[0.056, 0.119]} \\
    \bottomrule
  \end{tabular}
  \vspace{2pt}
\end{table}

\begin{figure}
  \centering
  \includegraphics[width=0.88\linewidth]{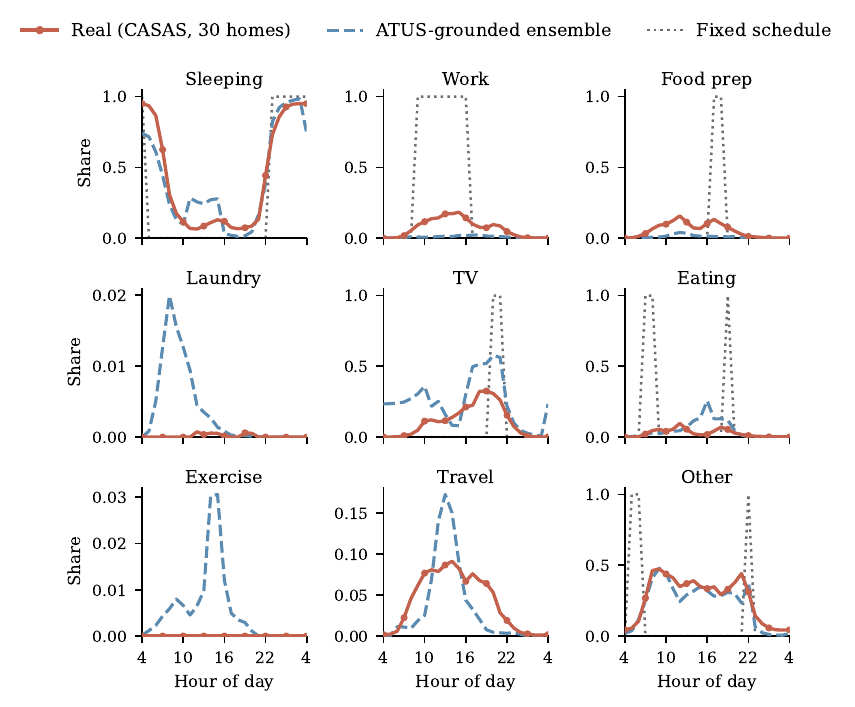}
  \caption{Population activity distribution by hour of day (4\,a.m.--4\,a.m.) for each of the nine
  activity categories, pooled over the 30 CASAS homes: real occupants (red, solid with markers), the
  ATUS-grounded agent ensemble (blue, dashed), and the fixed schedule (gray, dotted). The ATUS ensemble tracks the real distribution
  across categories, whereas the fixed schedule is rigid and blocky---over-assigning work and spiking
  meals at fixed hours---which is why it departs from the real population at the distributional level
  despite winning individual-level F1.}
  \label{fig:behavioral}
\end{figure}

At the individual level, Table~\ref{tab:behavioral} shows the fixed schedule
achieving the highest individual-match score (HAR macro-F1, 0.170) among all conditions, including every ATUS-grounded
one. This result follows from the evaluation level rather than from a limitation of the grounding
method: a population-representative generator is here being scored against one specific person,
and a baseline that commits to a single mode-predicting routine will outperform any generator built
to reproduce population diversity at this task. Mechanically, the fixed schedule's canonical routine
coincides with the population's modal activity at each hour---most occupants sleep overnight and many
are at work at midday---so predicting that one routine reliably matches an individual's dominant
hours, whereas a population-representative generator spreads its activity across the population's full
variety and therefore aligns less often with any single person. Notably, all five conditions score low
in absolute terms (macro-F1 $0.14$--$0.17$): the comparison is not between a good and a bad occupant
model but between conditions that are all poor at individual prediction, with the mode-predicting
baseline marginally the least poor. The edge reflects the metric's mismatch with a population model,
not a quality advantage of the fixed schedule. The claim this tier supports is therefore evaluated at the
population level: pooling all 30 CASAS homes into one distribution---each home's native annotations
mapped to BuildOcc's nine categories (Appendix~\ref{app:mappings}, Table~\ref{tab:casas-map})---and
comparing it against the pooled agent ensemble, every ATUS-grounded condition outperforms the fixed
schedule on both distributional mismatch (KL) and the largest distributional gap (KS). The fixed schedule matches any single occupant's mode closely but
reproduces behavior the pooled population does not exhibit---for example, allocating time to work for
the retired-adult stratum (each CASAS home is simulated by an agent of its matched demographic
stratum; Appendix~\ref{app:mappings})---so its population-level distribution departs systematically
from the real one; every
ATUS-grounded condition, by replaying real respondent-days, reproduces the pooled population more
closely (Figure~\ref{fig:behavioral}).

The smallest population distributional mismatch (KL 0.226) is achieved by Replayed diary + persistence, the condition that
adds realistic day-to-day timing variability to each replayed diary. That variability 
lands where intended: the wake-time within-person standard
deviation rises from a rigid 12 minutes to 64 minutes---close to the CASAS-measured 68.7---while the
population-level marginal is essentially untouched (distributional mismatch between the warped and rigid ensembles is
0.0013). Because the CASAS timing priors exist only for the retired-adult stratum, this day-to-day
realism does not yet extend to the working-age strata, an open limitation.

A paired bootstrap over the 30 homes confirms that the population-level gap is not an artifact of
sampling: every ATUS-grounded condition beats the fixed schedule on KS with a 95\% interval,
decisively---the one-sided bootstrap gives $p<0.001$ for every grounded arm. The distributional-mismatch differences, by
contrast, are directional but not individually significant at this sample size---even Replayed diary
+ persistence, the closest arm, separates from the fixed schedule on distributional mismatch only marginally
($p\approx0.06$)---which is why the tier's claim rests on the largest-gap separation rather than any
single condition's distributional-mismatch margin. Read in absolute terms, the largest-gap match is close: across the grounded
conditions, the largest gap between the agent's activity distribution and the real occupants' is only
5--8\%. The moderate distributional mismatch, by contrast, partly reflects a genuine
population difference: the agent draws from \emph{national} ATUS retirees, whereas the CASAS homes
are one specific retirement community, so even a perfect agent could not drive it to zero. The tier's
evidence is therefore the ablation ordering, strongest on the largest gap.

\subsection{Load tier: timing and magnitude}
Having established that the agent's routine matches real occupants at the population level, this
tier asks whether that routine places energy-relevant appliance use at realistic times of day and,
secondarily, whether the resulting energy use lands on the correct magnitude. Table~\ref{tab:load}
reports both, using cooking---the appliance directly and uniquely driven by ATUS's food-preparation
activity---as the primary end-use, on 19 Pecan Street homes with metered cooking circuits over
summer 2023. Of the five grounding conditions traced through the behavioral tier
(Table~\ref{tab:behavioral}), the load tier evaluates the three that span the relevant range---the
fixed schedule as the floor, the per-step population marginal as the sharpest pooled
distribution, and the replayed diary with persistence as the recommended coherent configuration. The
two intermediate coherence rungs (population episodes and the plain replayed diary) differ from these
chiefly on the behavioral coherence axis that Table~\ref{tab:behavioral} already resolves, and are
not evaluated separately on load.

\begin{table}
  \centering \footnotesize
  \caption{Load timing (Pearson $r$, distributional KL) and magnitude (MBE, CVRMSE) by condition,
  Pecan Street, 19 cooking-metered homes. Brackets give 95\% bootstrap confidence intervals over the
  homes.}
  \label{tab:load}
  \setlength{\tabcolsep}{3.5pt}
  \begin{tabular}{@{}lcccc@{}}
    \toprule
    Condition & cooking $r$ & cooking KL & cooking MBE & CVRMSE \\
    \midrule
    Fixed schedule                & 0.76 {\scriptsize[0.23, 0.89]} & 1.39 {\scriptsize[0.96, 2.06]} & $+136.8\%$ {\scriptsize[$+78.2$, $+255.7$]} & 712\% {\scriptsize[487, 1138]} \\
    Population marginal           & 0.91 {\scriptsize[0.55, 0.93]} & 0.065 {\scriptsize[0.064, 0.261]} & $-13.5\%$ {\scriptsize[$-34.1$, $+29.4$]} & 75\% {\scriptsize[58, 143]} \\
    Replayed diary + persistence  & 0.88 {\scriptsize[0.35, 0.93]} & 0.229 {\scriptsize[0.154, 0.832]} & $-1.5\%$ {\scriptsize[$-31.2$, $+55.1$]} & 84\% {\scriptsize[71, 166]} \\
    \bottomrule
  \end{tabular}
\end{table}

\begin{figure}
  \centering
  \includegraphics[width=0.82\linewidth]{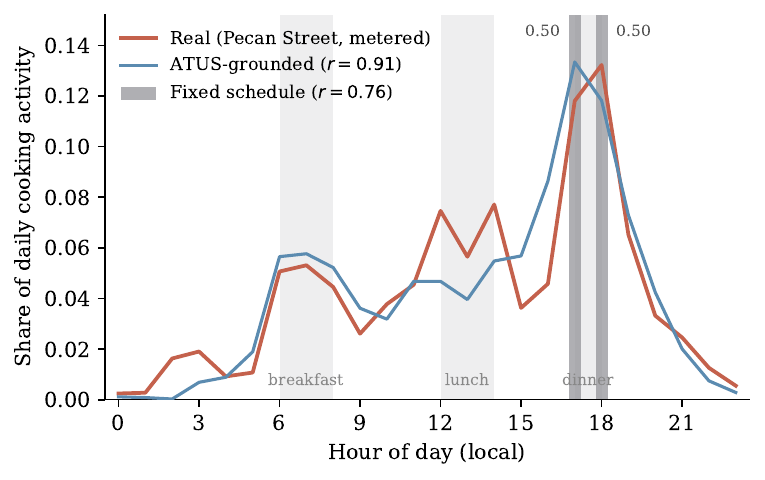}
  \caption{Diurnal cooking activity (share of daily cooking by hour), Pecan Street: real metered
  cooking (red), the ATUS-grounded agent ($r=0.91$, blue), and the fixed schedule ($r=0.76$, gray).
  The grounded agent reproduces the real three-meal pattern---breakfast, lunch, and the dinner peak at
  17--18\,h---while the fixed schedule, though peaking in the right window, concentrates all cooking
  into two rigid hour-spikes.}
  \label{fig:load}
\end{figure}

The Population marginal condition reproduces the real three-meal pattern in cooking
timing---breakfast at 6--8h, lunch at 12--14h, and a dinner peak at 17--18h---closely enough to
place its peak at 17h against a real peak of 18h---a strong timing correlation (Pearson $r=0.91$). The fixed schedule, whose
DOE-derived cooking-range fractions likewise peak at dinner, places its cooking peak in the right
window and so attains a moderate correlation ($r=0.76$)---but it collapses all cooking into two rigid
hour-long spikes rather than distributing it across the real meal pattern, so its distributional
agreement is far worse than any grounded condition (cooking distributional mismatch $1.39$ versus $0.065$ for Population
marginal). Its failure is therefore one of concentration and magnitude, not of peak timing.
Replayed diary + persistence tracks the timing almost as closely ($r=0.88$, peak also
at 17h). The residual gap is one of marginal sharpness, not timing: cooking distributional mismatch and timing correlation measure how
well the ensemble's pooled cooking-hour distribution matches the population's, which per-step
population sampling maximizes by construction---it draws directly from that marginal at every
step---whereas the replayed diary reproduces the same marginal only in aggregate, over coarser real
meal episodes. Within-person coherence---following one real person's sequence rather than redrawing
each step---is a separate axis that these pooled-timing metrics do not reward, so the diary gives up a
little marginal sharpness (cooking distributional mismatch $0.065\rightarrow0.229$) while barely moving the timing
correlation ($r\,0.91\rightarrow0.88$). Load timing is thus a marginal property that per-step sampling
captures most tightly, whereas coherence is what turns the ensemble into usable individuals rather
than a population average---at negligible cost to timing (Figure~\ref{fig:load}). The condition that
leads these pooled-timing metrics is therefore the per-step population marginal---the same condition
the behavioral tier flags as belonging to no coherent individual---while the configuration intended
for deployment is the replayed diary with persistence, which trades a little marginal sharpness for a
real routine. The metric leader and the recommended condition are deliberately distinct, a
distinction developed in Section~\ref{sec:discussion}.

The same pipeline generalizes to two further end-uses, with results that together delineate the
method's scope rather than confirming it uncategorically. Laundry, which ATUS represents with its
own dedicated activity, tracks reasonably under Population marginal grounding (timing correlation $r=0.84$, peak at
13h against a real peak of 15h); the fixed schedule never produces a laundry event. The
dishwasher, by contrast, has no dedicated ATUS activity and is therefore driven by the same
food-preparation category as cooking; because dishwasher use in practice follows dinner rather than
dinner preparation, this category is a poor proxy for its timing, and the correlation is negative
($r=-0.25$, agent peak 17h against a real peak of 21h). This is a taxonomy limitation rather than a
grounding failure---ATUS's food-preparation category conflates meal preparation, cleanup, and
dishwashing, so a single activity category cannot resolve appliances that run at distinct times of
day---and it is reported here as a boundary condition on the method's applicability.

Magnitude follows the same ordering. Cooking energy predicted from activity duration and an
independently fit appliance power lands within $-1.5\%$ of measured energy for Replayed diary +
persistence---inside ASHRAE Guideline 14's $\pm 10\%$ tolerance for mean bias error---while
Population marginal is close ($-13.5\%$) and the fixed schedule over-predicts massively ($+136.8\%$),
a consequence of holding cooking active for two full hours every day. Load shape,
measured by CVRMSE, improves with grounding by a similar margin (75--84\% for the two
ATUS-grounded conditions versus 712\% for the fixed schedule) but does not meet Guideline 14's
30\% threshold under any condition. This is expected rather than a failure of grounding: Guideline
14's threshold is calibrated for whole-building energy, and a single appliance circuit at hourly
resolution is a substantially harder target---roughly 47\% of the daily energy spread in the real
cooking circuit comes from variation in power draw per cooking event, not from variation in cooking
duration, a source of error no duration-only model can close. The magnitude result is therefore
reported as a timing-and-level claim, not a whole-building CVRMSE claim.

The bootstrap intervals sharpen this reading rather than soften it. The fixed schedule's average-bias (MBE)
interval excludes zero, so it is significantly biased, whereas both grounded conditions' MBE
intervals include zero and are thus statistically unbiased; and the fixed schedule's CVRMSE interval
($[487,1138]\%$) does not overlap either grounded interval, so the shape improvement is significant
even though the individual grounded intervals are wide at 19 homes.

\subsection{Reactive tier: dynamic-pricing demand response}
The reactive tier tests whether the occupant agent reproduces the demand response measured under real
dynamic pricing. Its ground truth is the Low Carbon London trial's High-price response: a
between-household difference-in-differences of $-7.2\%$ (households curtail). Because the agent's
routine and comfort preference are fixed independently of price, any load change under the price
signal is attributable to the language model rather than the grounding---making this the one tier
whose result tests the model's own price response against measured data.

\begin{table}
  \centering
  \caption{High-price demand response by model vs.\ the real Low Carbon London dynamic time-of-use difference-in-differences ($-7.2\%$).
  Direction is invariant (100\% of high-price responders curtail); the response rate is
  highest for the frontier model. Brackets give 95\% bootstrap confidence intervals over the valid
  agents (20 for each local model, 19 for Claude Haiku 4.5).}
  \label{tab:reactive}
  \begin{tabular}{@{}lcc@{}}
    \toprule
    Model & Response rate & Population effect \\
    \midrule
    qwen2.5:32b      & 30\% & $-3.17$ {\scriptsize[$-5.47$, $-0.96$]} \\
    mistral-nemo:12b & 35\% & $-5.54$ {\scriptsize[$-9.15$, $-2.31$]} \\
    Claude Haiku 4.5 & 74\% & $-7.51$ {\scriptsize[$-11.83$, $-4.45$]} \\
    \midrule
    \emph{Real (Low Carbon London)} & --- & $-7.2$ \\
    \bottomrule
  \end{tabular}
\end{table}

\begin{figure}
  \centering
  \includegraphics[width=0.78\linewidth]{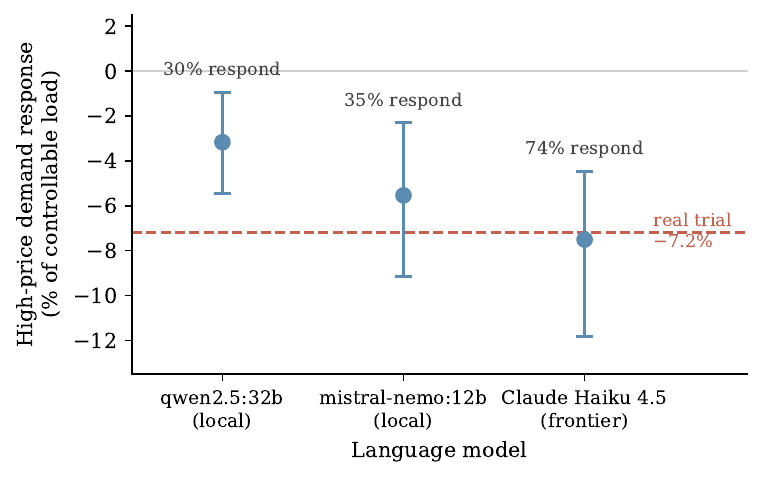}
  \caption{High-price demand response by model against the real Low Carbon London dynamic time-of-use
  difference-in-differences (dashed line, $-7.2\%$). Points are population-mean effects with 95\%
  bootstrap confidence intervals over the valid agents (20 for each local model, 19 for Claude Haiku
  4.5); response rates are annotated above each.
  Every interval excludes zero---a statistically real curtailment at all three capability levels---and
  the frontier model's interval contains the measured $-7.2\%$; the response rate is highest
  for the frontier model.}
  \label{fig:reactive}
\end{figure}

Table~\ref{tab:reactive} and Figure~\ref{fig:reactive} report the High-price response across three language models spanning
capability. Two findings hold across all three. First, the direction is invariant: every agent that
responds curtails---100\% sign agreement with the real trial, never a wrong-signed response---and
every model's population-effect interval excludes zero, so the curtailment is statistically real at
all three capability levels. Second, the response rate and the mean effect are both largest for the
frontier model: the two local models respond at 30--35\% of agents for a population effect of
$-3.2\%$ to $-5.5\%$, while the frontier Claude Haiku 4.5 responds at 74\% and reaches $-7.51\%$. With
only three models, differing in size, vendor, and training, this ordering is best read as a consistent
trend rather than an isolated capability effect.
The frontier mean is also sensitive to one agent, whose load was 38.2\% lower under the High price
because its Normal-price copy started the dishwasher and its High-price copy did not. Without that
agent the mean is $-5.8\%$ $[-7.8, -3.8]$, close to the $-5.5\%$ of mistral-nemo:12b, and the median
is $-6.5\%$ with or without it. The response rate therefore separates the frontier model from the
local models more clearly than the magnitude does.
This frontier value lands close to the measured $-7.2\%$, but the two are expressed on
different denominators---the agent effect is a share of controllable load, and the real
difference-in-differences a share of whole-household load---so the closeness is a plausibility check
on magnitude, not a like-for-like match. What the data support without qualification are the
invariant curtailment direction, its statistical reality at every capability level (each interval
excludes zero), and the higher response rate of the frontier model.
This price-blind construction is what lets the tier stand without a separate ablation arm, testing the
response directly against the measured trial.

A correctly-signed response is not guaranteed by construction. An agent that ignored the price would
not respond at all---and indeed the response rate is well below 100\% and bound by model
capability---while a poorly calibrated one could over-curtail, curtail under the wrong signal, or, as
the Low-price results show (Section~\ref{sec:discussion}), fail to shift load when curtailment is not the
appropriate response. The informative content of this tier is therefore the \emph{invariance} of
direction under a genuine price signal and the capability-bound response rate, not the mere fact that
some agents curtail.

\subsection{ATUS vs.\ Homer grounding (AgentSense comparison)}
\label{sec:homer}
The preceding tiers compare grounded conditions against the fixed-schedule baseline; this final analysis
instead compares ATUS grounding against the specific competing method the study is positioned
against---the small-sample few-shot grounding of AgentSense~\cite{leng2025agentsense}, which draws
its routines from the five-household Homer dataset. Holding the language model, prompt scaffold, and
nine-category output fixed---AgentSense's open free-text schedules are aligned to the nine categories
by the keyword rules in Appendix~\ref{app:mappings} (Table~\ref{tab:homer-map})---only the grounding
source is varied: ATUS population grounding versus a Homer-style few-shot scheduler reproduced from
AgentSense's own prompt and example schedules. The
comparison is scored on both the behavioral and the load-timing tier.

\begin{table}
  \centering
  \caption{ATUS vs.\ Homer few-shot grounding, both tiers. Mixed on HAR/distributional;
  a clean, statistically significant ATUS win on load timing. HAR entries list the two ATUS variants
  (per-step / replayed diary).}
  \label{tab:homer}
  \begin{tabular}{@{}lcc@{}}
    \toprule
    Tier / metric & ATUS & Homer (few-shot) \\
    \midrule
    HAR KL          & 0.575 / 0.588 & 0.677 \\
    HAR KS          & 0.187 / 0.164 & 0.131 \\
    Load-timing KL  & 0.065 & 0.480 \\
    Load-timing $r$ & 0.912 & 0.843 \\
    \bottomrule
  \end{tabular}
\end{table}

On the load-timing tier---the tier closest to energy use, carried here chiefly by cooking---ATUS grounding wins cleanly and significantly.
The ATUS-grounded agent---here the per-step population marginal, the condition that matches the
population's cooking-hour distribution most tightly (Section~\ref{sec:results})---places cooking load with a
distributional mismatch (KL) of 0.065 against the real Pecan Street profiles, versus 0.480 for the Homer-style
few-shot scheduler; a paired bootstrap over the 19
homes puts the difference at $\Delta\mathrm{KL}=0.414$ $[0.078, 0.761]$, $p\approx0.006$. Population
grounding therefore reproduces real occupant load timing significantly better than small-sample
few-shot grounding---the study's primary quantitative contribution over the competing method. This
comparison uses the per-step population marginal---the ATUS condition that matches the cooking-hour
distribution most tightly, and therefore the strongest test of grounding \emph{source} against the
few-shot baseline. The replayed-diary configuration recommended for deployment trades a little of this
marginal sharpness for within-person coherence at negligible cost to timing (Section~\ref{sec:results}), so
the grounding-source advantage shown here is conservative for the deployed configuration rather than
specific to a condition that would not be used. The
same ordering appears in the Pearson correlation (ATUS $r=0.912$ vs.\ Homer $0.843$), but that
difference is not statistically significant at 19 homes ($p\approx0.22$); the claim therefore rests
on distributional mismatch, with the timing correlation reported only as a consistent point estimate.

On the behavioral (HAR/distributional) tier the picture is mixed and is reported as such. ATUS
grounding wins on distributional mismatch (KL), the primary behavioral metric, beating Homer few-shot (0.575/0.588 vs.\ 0.677)
and far beating the fixed-schedule and rule baselines. On the largest distributional gap (KS), however, Homer edges ATUS (0.131 vs.\
0.164/0.187), and the demographic split is telling: ATUS wins the working-age home while Homer wins
the elderly home. That elderly-home loss traces to a category-mapping artifact rather than to
grounding quality---the retired stratum's leisure time maps onto the tv category where the real
annotations use a generic other label---so it marks a boundary of the activity taxonomy, not
evidence that Homer grounds routines better. HAR macro-F1 is near 0.15 for every condition,
uninformative in this individual-prediction regime. The defensible cross-tier claim is therefore
specific: population grounding reproduces real occupant load timing better than few-shot grounding,
with the behavioral tier supporting the distributional-mismatch ranking but not carrying the headline.

\section{Discussion}
\label{sec:discussion}

\subsection{What the validation establishes}
The study set out to answer whether an LLM occupant agent can represent realistic routines and
adaptive behaviors without being fit to the data it is validated against. The three tiers answer it
in two parts. The behavioral and load-timing tiers show that ATUS population grounding reproduces
measured activity distributions and measured appliance-load timing on datasets the agent was never
shown---so the routine is realistic, and realistic because of population grounding rather than
tuning to any occupant. The reactive tier adds the energy-response dimension the other two cannot reach. Because the schedule
and the comfort preference are both blind to price, the demand response the agent produces under a
real dynamic-pricing signal is attributable to the language model rather than to the grounded routine,
and can therefore be tested directly against the response measured in the trial: correctly signed
across every model tested and, on the frontier model, of the same order as the measured population response
($-7.51\%$ against $-7.2\%$), although the agent effect is a share of controllable load and the
measured one a share of whole-household load. The division of labor is therefore not merely an architecture but the design that makes this
comparison well-posed: because the other tiers hold the routine fixed and blind to price, the price
response---and only the price response---is what the reactive tier puts to a measured test. Separating the
language model's reasoning from the grounding it operates on echoes a broader pattern in LLM building
applications---for instance, decoupling ontology reasoning from building-instance grounding in
knowledge-graph question answering~\cite{jung2026brick}. The instrument
itself is described in the accompanying software release~\cite{jung2026buildoccsw,jung2026buildocc}; the contribution
here is the evidence, across three measured datasets, of what that instrument reproduces and where
it stops.

This framing also settles the one result that reads as a loss. At the individual level a
mode-predicting fixed schedule scores higher on the individual-match score (activity-recognition F1) than any grounded condition.
This is the expected behavior of a population-representative generator, not a defect: a model built
to reproduce a population's diversity should not, and cannot, match one specific person's timeline
better than a baseline that commits to that person's single most common activity---the same pattern
is well established for personal comfort models, which outperform population-average models such as
PMV~\cite{fanger1970thermal} at predicting an individual's response~\cite{kim2018personal}. Reporting each
metric at the level its claim is made---population-to-population---is a deliberate stance; stating it
explicitly is what keeps the comparison honest rather than inviting the objection that a fixed
schedule simply scores higher.

A sharper form of that objection holds that the behavioral and load tiers validate \emph{distributions
rather than behaviors}---that they compare one dataset's activity distribution against another's. But a
population-representative generator can be validated in no other way: it produces an ensemble of
occupants, not a single trajectory, so scoring its output distribution against independently measured
reality is the appropriate and only well-posed test, individual-trajectory matching being the
ill-posed comparison the fixed schedule wins. Moreover, the comparison discriminates generation
quality, not dataset similarity: methods drawing on the same ATUS data score very differently (distributional mismatch, KL
$0.23$ for replayed diaries versus $0.38$ for a fixed schedule, and worse for an unconstrained LLM),
and it surfaces behavioral defects---such as the per-step centroid's roughly 50 daily activity
switches against a real 22---that appear only when behavior is generated and scored against reality.
These two tiers validate the grounding by design; the reasoning layer's own behavior is validated
separately by the reactive tier. What an ensemble of LLM-simulated agents can and cannot reveal
about a real system remains an open question in its own right~\cite{jung2026simusers}; the position
taken here is to settle it empirically, tier by tier, against measured data rather than against the
agents themselves.

These findings carry a practical implication for building energy modeling. A population-grounded
occupant agent supplies behavioral inputs---activity-driven appliance schedules and price-responsive
load---to a building energy tool without instrumenting the specific building or fitting a bespoke
occupant model, the two costs that most limit data-driven occupant modeling at scale. The behavioral
and load tiers show those inputs are realistic at the population level; the reactive tier shows the
same agent can stand in for occupants in a demand-response or dynamic-tariff study, where the
quantity of interest is precisely the price elasticity the language model supplies. Although
occupant activities govern only a minority of whole-home electricity---most of it is weather-driven
HVAC---that minority is exactly the controllable, grid-relevant slice a demand-response program
targets, so the agent's energy relevance concentrates where behavior has leverage rather than where
consumption is largest. For such a substitution, the replayed-diary grounding---each agent one real
respondent-day, with persistence added where longitudinal timing data exist---is the configuration to
deploy: it produces coherent individual occupants and matches real load timing ($r=0.88$) nearly as
tightly as the per-step population marginal. That marginal, with its roughly 50 activity switches per
day, is better understood as the distributional reference against which timing is judged than as an
occupant to simulate. The method's boundaries---population rather than individual fidelity,
curtailment rather than shifting---define where such a substitution is currently sound, and are as
much a part of the contribution as the positive results.

One design choice deserves explicit reflection. Grounding the routine in fixed activity diaries
deliberately constrains the language model: the agent does not decide afresh what to do each day, as
an unconstrained LLM occupant might, but executes a prescribed routine and reasons only where the
design exposes a decision---here, the price response. This bounds the very capacity---open-ended
contextual reasoning---that motivates using a language model in the first place, and a fully
autonomous agent that composes its own routine would be a more natural expression of the paradigm.
The constraint is nonetheless deliberate: an unconstrained agent's behavior cannot be validated
against measured population data, because it is grounded in nothing external, whereas a routine tied
to real diaries can. The present design therefore trades some of the model's autonomy for
testability, and its results should be read in that light---not as evidence of what an unconstrained
LLM occupant would do, but as evidence that a population-grounded one reproduces measured behavior
and, where it is free to reason, measured price response.

\subsection{Limitations}
Several boundaries are stated plainly. No single population is validated across all three tiers: the
behavioral tier draws on an elderly-skewed U.S.\ smart-home collection, the load tier on Austin
submetered homes, and the reactive tier on a U.K.\ dynamic-pricing trial. The agent architecture is
identical across them, but the evidence is assembled from disjoint populations and geographies rather
than from one cohort carried end to end---so the claim is that the \emph{same design} reproduces each
measured quantity, not that one validated household exhibits all three. The behavioral claim is population-to-population only; the
agent is a population-representative generator, not a personal predictor, and the CASAS population it
is matched against is elderly-skewed, so the match is against a specific subpopulation rather than
the general public. Day-to-day timing variability is grounded only on the retired stratum, the sole
demographic for which CASAS provides longitudinal single-resident coverage at scale, so persistence
for working-age occupants remains unvalidated. On magnitude, no condition's hour-by-hour error (CVRMSE) clears ASHRAE
Guideline 14's whole-building threshold, because a single spiky appliance circuit is a harder target
than whole-building energy; the load claim is consequently one of timing and level, not of
whole-building accuracy. The reactive tier is a single-decision harness, which produces two bounded limitations. First,
agents curtail under High prices but do not proactively shift load into the cheap Low-price window:
every model's Low-price effect straddles zero (Haiku $+0.6\%$ $[-0.3, +2.0]$; the two local models
slightly negative), far from the trial's measured $+5.8\%$, because load-shifting---deferring the
dishwasher, pre-cooling---is inherently multi-timestep and the single-decision harness cannot
represent it. Second, the response rate is bounded by model capability rather than the harness: the
frontier model responds at 74\%, while the local models respond at 30--35\% with the correct
direction. With 19 or 20 agents per model, a single agent can move the mean effect by more than one
percentage point, so the magnitudes are less certain than the direction. Finally, the grounding-source comparison is significant on load-timing
distributional mismatch (KL) but mixed on the behavioral tier, and appliances that share one coarse ATUS category, such as the
dishwasher inheriting food-preparation timing, are mistimed by construction. These are scope
conditions, not caveats to be explained away: each marks where the method's evidence ends.

\section{Conclusion}

The occupant models embedded in building energy tools remain weak proxies for real behavior, and the
LLM agents proposed to replace them had not been validated against the energy that behavior produces.
This study confronted that gap by validating a single LLM occupant agent---grounded in
population-scale activity diaries from the American Time Use Survey and built on a division of labor
between a fixed routine and an LLM reasoning layer---against three independent datasets of measured
behavior and energy, each scored at the level of claim it supports.

Population grounding alone, without a bespoke model of any occupant, proved sufficient for realism.
The agent reproduced the activity distribution of a real occupant population and placed metered
appliance load at the right times of day, on data it was never fit to, and did so as a set of
coherent individuals rather than a population average. Against the small-sample few-shot grounding
used by prior LLM occupants, it reproduced real load timing significantly better---the study's
central result on the load-timing tier.

The reactive tier tested the agent's price response against a measured demand-response trial. Because
the routine is blind to price by construction, the response the agent produced under a real
dynamic-pricing signal was attributable to the language model rather than the grounding, and correct
in direction across every model tested; on a frontier model the mean effect was of the same
order as the measured one, though on a controllable-load basis, and the response rate was the highest
of the three models tested.

The method's boundaries are as much a part of the contribution as its successes: the agent is a
population-representative generator, not a personal predictor; its load claim concerns appliance
timing, not whole-building accuracy; and it curtails under high prices without yet shifting load into
cheaper windows. Grounding the routine also, by design, bounds the model's autonomy---the price paid
for behavior that can be checked against measured data at all.

Several extensions follow directly---a finer activity taxonomy for appliances that share one coarse
category, a multi-timestep harness to test load-shifting rather than curtailment, longitudinal data
to extend day-to-day realism beyond the retired stratum, and coupling into a whole-building
simulation to close the loop from occupant activity to building energy. The core finding already
stands: a population-grounded LLM occupant agent reproduces measured behavior and measured price
response, giving building-energy and demand-response studies a source of realistic, adaptive occupant
behavior that requires neither instrumenting a specific building nor fitting a bespoke model of any
occupant.

\availability{The BuildOcc platform and its ATUS-derived activity tables are openly released and archived at
Zenodo~\cite{jung2026buildoccsw} (v1.0.1; source at
\url{https://github.com/humanbuildingsynergy/BuildOcc}), and described in a companion
software paper~\cite{jung2026buildocc}. The validation runs used a development version of the
platform. It differs from v1.0.1 in the definition of the unemployed-adult stratum and adds the
replayed-diary grounding, the few-shot comparison scheduler, and the scoring code. This version is
available from the author on request. The validation datasets are available from their original
providers: the American Time Use Survey, the CASAS smart-home collection, and the Low Carbon London
trial are publicly accessible, and Pecan Street data are available under institutional access, as
described in the manuscript.}
\credit{\textbf{Wooyoung Jung:} Conceptualization, Methodology, Software, Validation, Formal analysis,
Investigation, Data curation, Writing -- original draft, Writing -- review \& editing, Visualization.}
\competing{The author declares that he has no known competing financial interests or personal relationships that
could have appeared to influence the work reported in this paper.}
\ethics{This study did not involve human participants or the collection of new personal data. All analyses
use publicly available or institutionally licensed secondary datasets---the American Time Use Survey,
the CASAS smart-home collection, Pecan Street, and the Low Carbon London trial---used in accordance
with their respective terms of access; ethical approval was therefore not required.}
\acknowledgments{This material is based upon work partially supported by the National Science Foundation under Grant
No.\ 2519054. Any opinions, findings, and conclusions or recommendations expressed in this material
are those of the author and do not necessarily reflect the views of the National Science Foundation.}
\aiuse{During the preparation of this work the author used Anthropic's Claude, a large language model, to
assist with improving the language and clarity of the manuscript. After using this tool, the author 
reviewed and edited the content as needed and takes full responsibility for the content of the publication.}

\appendix
% elsarticle numbers appendix floats A.1, A.2, ...; article does not, so keep that here
\setcounter{table}{0}
\setcounter{figure}{0}
\renewcommand{\thetable}{\Alph{section}.\arabic{table}}
\renewcommand{\thefigure}{\Alph{section}.\arabic{figure}}
\section{Fixed-schedule baseline and activity mappings}
\label{app:mappings}

This appendix specifies, in the order they are first referenced in the main text, the
fixed-schedule baseline (Section~\ref{sec:conditions}) and the activity-vocabulary mappings that align the
agent's nine-category output to each validation dataset's own annotations for scoring.

\subsection{Fixed-schedule baseline: derivation and specification}
The fixed schedule (Section~\ref{sec:conditions}) is the study's control condition: a single deterministic
day, applied identically to every agent regardless of demographic stratum or day of week. To keep it
defensible rather than arbitrary, it is not hand-authored but derived from the published hourly
fractional schedules of the U.S. Department of Energy residential prototype building model---the same
DOE PNNL single-family prototype (climate zone 2B, IECC~2021) used elsewhere in this study to
generate zone temperatures~\cite{doe2023prototypes}. Those schedules descend in turn from the
NREL/Building~America residential benchmark~\cite{wilson2014bahsp} and RECS appliance
data~\cite{eia2023recs}, so the baseline inherits an established, citable provenance.

Four of the prototype's published hourly end-use profiles are used---occupancy, lighting,
cooking-range, and miscellaneous plug load, each a fraction (0--1) of peak by hour. A fixed rule maps
them to BuildOcc's activity categories, each clause keyed to one published end-use signal: an hour
with lights off while the home is occupied is \emph{sleeping}; an hour with the home mostly empty is
\emph{work} (the dominant out-of-home activity the working-household occupancy profile encodes---the
single interpretive choice in the mapping); strong cooking-range use is \emph{food preparation} and
moderate use is a \emph{meal}; the evening plug-load peak is \emph{television}; any remaining
awake-at-home hour is \emph{other}. Because the prototype's core schedules are specified for all days
alike, the result is one all-days profile (Table~\ref{tab:fixed-sched}); each 15-minute step inherits
the category of its hour. Activities with no coherent signal in these residential end-use
schedules---exercise, laundry, and travel---do not appear; this is an honest limit of the source, not
a modeling omission, and it only weakens the baseline, which is its intended role.

The schedule this derivation produces is a conventional single-household day: overnight sleep, a
morning meal, a daytime away-from-home block, an evening centered on dinner preparation and
television, and a short pre-sleep wind-down. It serves throughout as the fixed-schedule floor against
which every ATUS-grounded condition is read---so that the gap between the grounded conditions and this
baseline measures what population grounding contributes over a standard, published fixed-schedule
default rather than an arbitrary one.

\begin{table}
  \centering \footnotesize
  \caption{Fixed-schedule baseline (all days): each hour's activity category derived from the DOE
  residential prototype's published end-use fractional schedules~\cite{doe2023prototypes}. Hours are
  collapsed where consecutive hours share a category; each 15-minute step inherits its hour's
  category.}
  \label{tab:fixed-sched}
  \begin{tabularx}{\linewidth}{@{}ll>{\raggedright\arraybackslash}X@{}}
    \toprule
    Hours & Activity category & Derived from (prototype end-use signal) \\
    \midrule
    00:00--04:59 & Sleeping           & lighting off while home occupied \\
    05:00--06:59 & Other              & awake at home, no dominant end-use \\
    07:00--08:59 & Eating (breakfast) & morning cooking-range use \\
    09:00--16:59 & Work (away)        & occupancy low (home empty) \\
    17:00--18:59 & Food preparation   & cooking-range peak \\
    19:00--19:59 & Eating (dinner)    & post-peak cooking-range use \\
    20:00--21:59 & TV                 & plug-load evening peak \\
    22:00--22:59 & Other              & awake, pre-sleep wind-down \\
    23:00--23:59 & Sleeping           & lighting off while home occupied \\
    \bottomrule
  \end{tabularx}
\end{table}

The behavioral tier and the AgentSense comparison (Section~\ref{sec:homer}) score the agent's
activity---expressed in BuildOcc's nine categories (sleeping, work, food preparation, laundry, TV,
eating, exercise, travel, and other)---against ground truth annotated in each dataset's own
vocabulary. Aligning those vocabularies to the nine categories is a methodological choice that
affects the reported distributional mismatch, largest-gap, and individual-match metrics, so the mappings are given here in full, with every non-obvious
call noted. The ATUS-to-category map used to build the agent's \emph{own} routine is part of the
platform and is documented in the software release~\cite{jung2026buildoccsw}; only the
validation-specific mappings appear below.

\subsection{CASAS labels to categories (behavioral tier)}
Every distinct CASAS label observed across the 30 single-resident homes is mapped
(Table~\ref{tab:casas-map}), so category coverage is complete and each choice is auditable. Two
calls are consequential and were expert-reviewed. \emph{Relax}---aruba's large leisure
catch-all---maps to \emph{other} rather than \emph{TV}, kept conservative because it spans both; this
single choice is the source of the elderly-home largest-gap artifact reported in Section~\ref{sec:homer}.
\emph{Wash\_Dishes} maps to \emph{food preparation} rather than \emph{other}, because it is a kitchen
device-use signal and ATUS's food-preparation category includes cleanup. Work labels (e.g.,
\emph{Desk\_Activity}) map to \emph{work} even for the retirement-community homes---a documented
tension between the label and the residents' employment status.

\begin{table}
  \centering \footnotesize
  \caption{CASAS activity labels mapped to BuildOcc's nine categories (behavioral-tier ground
  truth). Resident tags (\texttt{R1\_}, \texttt{R2\_}) are stripped before mapping.}
  \label{tab:casas-map}
  \begin{tabularx}{\linewidth}{@{}l>{\raggedright\arraybackslash}X@{}}
    \toprule
    Category & CASAS labels \\
    \midrule
    Sleeping & Sleep, Sleeping, Sleeping\_in\_Bed, Sleep\_Out\_Of\_Bed, Nap \\
    Work & Work, Desk\_Activity, Group\_Meeting, Work\_On\_Computer,
      Work\_\{Table, At\_Desk, At\_Table, Bedroom\_1, Bedroom\_2, LivingRm\} \\
    Food preparation & Meal\_Preparation, Kitchen\_Activity, Cook\{, \_Breakfast, \_Lunch, \_Dinner\},
      Wash\_Dishes, Wash\_\{Breakfast, Lunch, Dinner\}\_Dishes \\
    Laundry & Laundry \\
    TV & Watch\_TV \\
    Eating & Eating, Eat\{, \_Lunch, \_Dinner\}, Breakfast, Lunch, Dinner, Snack, Drink,
      Dining\_Rm\_Activity \\
    Exercise & Yoga, Exercise \\
    Travel & Leave\_Home, Enter\_Home, Step\_Out \\
    Other & Relax, Read, Meditate, Phone, Entertain\_Guests, Housekeeping, Chores, Bathing, Toilet,
      Dress, Groom, Personal\_Hygiene, Bed\_to\_Toilet, Night\_Wandering, Wake, Go\_To\_Sleep,
      \{Morning, Evening\}\_Meds, Take\_Medicine, Respirate \\
    \bottomrule
  \end{tabularx}
\end{table}

\subsection{CASAS home to persona}
Each CASAS home is simulated by an agent of a matched demographic stratum: the 28
retirement-community homes and the aruba testbed are assigned the retired-older-adult persona, and
the milan testbed the employed-single-adult persona. This assignment fixes which stratum's ATUS
diaries the agent draws; it does not enter the activity scoring, which compares distributions over
the nine categories.

\subsection{AgentSense free-text to categories (grounding comparison)}
AgentSense emits daily schedules as free-text activity names from an \emph{open} vocabulary (the
language model invents names such as \texttt{vegan\_cooking\_experiment}), not restricted to Homer's
22 activities. Each name is normalized and mapped by ordered, first-match keyword rules
(Table~\ref{tab:homer-map}), applied identically to the Homer few-shot and unconstrained-LLM arms.
Order encodes precedence: food preparation is tested before eating (so ``dinner\_preparation'' is
preparation, not a meal) and travel before work (so ``commuting\_to\_work'' is travel). Substring
hazards are avoided deliberately---``bus'' and ``train'' are \emph{not} travel keywords, as they
would mis-route ``business'' and ``training.'' Anything unmatched maps to \emph{other}.

\begin{table}
  \centering \footnotesize
  \caption{Ordered keyword rules mapping AgentSense free-text activity names to BuildOcc's nine
  categories. The first category whose keyword appears as a substring of the normalized name wins.}
  \label{tab:homer-map}
  \begin{tabularx}{\linewidth}{@{}cl>{\raggedright\arraybackslash}X@{}}
    \toprule
    Order & Category & Example keywords (substring match) \\
    \midrule
    1 & Sleeping & sleep, nap, asleep, bedtime, go\_to\_bed \\
    2 & Laundry & laundry \\
    3 & Food preparation & cook, bake, meal\_prep, prepar, chopping, dishes, kitchen\_clean \\
    4 & Eating & breakfast, lunch, dinner, brunch, snack, meal, eat \\
    5 & Travel & commut, driving, drive, leave\_home, come\_home, transit, errand, walk\_to, shopping \\
    6 & Work & work, meeting, email, class, study, office, brainstorm, coding, research, project \\
    7 & Exercise & yoga, gym, workout, jog, run, walk, cycling, swim, sport, hike, pilates \\
    8 & TV & watching\_tv, television, movie, netflix, gaming, streaming, youtube \\
    --- & \emph{(default)} & other \\
    \bottomrule
  \end{tabularx}
\end{table}

\bibliographystyle{unsrtnat}
\bibliography{refs}

\end{document}